\documentclass[conference]{IEEEtran}
\IEEEoverridecommandlockouts

\usepackage{cite}
\usepackage{amsmath,amssymb,amsfonts}
\usepackage{graphicx}
\usepackage{booktabs}
\usepackage{multirow}
\usepackage{array}
\usepackage{xcolor}
\usepackage{url}
\usepackage[hidelinks]{hyperref}

\begin{document}

\title{Cross-Population Transfer of Foundation Models for Breast Density Classification}

\author{
\IEEEauthorblockN{Shahd Soliman\IEEEauthorrefmark{1},
Yalda Zafari\IEEEauthorrefmark{1},
Essam A. Rashed\IEEEauthorrefmark{2}\IEEEauthorrefmark{3},
Ahmed Bani-Mustafa\IEEEauthorrefmark{4},
Mohamed Mabrok\IEEEauthorrefmark{1}}
\IEEEauthorblockA{\IEEEauthorrefmark{1}Department of Mathematics and Statistics, Qatar University, Doha, Qatar}
\IEEEauthorblockA{\IEEEauthorrefmark{2}Graduate School of Information Science, University of Hyogo, Kobe 650-0047, Japan}
\IEEEauthorblockA{\IEEEauthorrefmark{3}Advanced Medical Engineering Research Institute, University of Hyogo, Himeji 670-0836, Japan}
\IEEEauthorblockA{\IEEEauthorrefmark{4}Mathematics and Physics Department, College of Engineering, Australian University (AU), Safat 13015, Kuwait}
}

\maketitle

\begin{abstract}
Foundation models are increasingly used as frozen feature extractors for mammography, yet their reliability when applied to screening populations different from those they were built on remains poorly characterized. What matters for deployment is not which model performs best on its own data but whose learned features transfer to a new population. In this study, we benchmark seven frozen backbones spanning mammography-specific (Mammo-CLIP and a CLAHE-preprocessed variant), general medical (BiomedCLIP, RadDINO), and general-purpose vision models (DINOv2, CLIP, and an ImageNet ResNet-50 baseline), using a single linear probe over breast density across three screening populations: two from the United States (RSNA and EMBED) and one from Vietnam (VinDr). We quantify transfer as the accuracy lost when a probe trained on one population is applied to another, and relate it to the distribution distance between populations in each model's feature space. Within any single population the models perform comparably and the mammography specialist holds no advantage, but under transfer their behavior diverges sharply. The loss a model suffers is governed not by whether it is a specialist but by how far the target population lies from the source, with the transfer drop rising consistently with this distance (Spearman $\rho = 0.80$). For the specialist, that distance tracks pretraining rather than image appearance: it transfers best to the only target population in its pretraining set (VinDr) yet is the most brittle model on a second US population it never saw (EMBED), despite that population being the most visually similar to its source. These findings indicate that mammography-specific pretraining and strong within-population accuracy do not guarantee transfer to new populations, and that foundation models should be evaluated on unseen populations before clinical deployment. 

\end{abstract}


\section{Introduction}
\label{sec:intro}

Breast cancer screening relies on mammography, which is also the primary modality for assessing breast density \cite{zafari2025multi, mammoclean}. Deep learning models are increasingly used to help read these images \cite{zafari2025hybrid}. Many of the strongest models today are built on \emph{foundation models}: large networks pretrained once on many images and then reused as a starting point for specific tasks. In mammography, this has produced two kinds of models. General models are pretrained on ordinary photographs or on broad medical images \cite{clip, dinov2, biomedclip, raddino}. Specialist models are pretrained directly on mammograms \cite{mammoclip}. It is natural to expect the specialist to read mammograms better, and within a single dataset it often does.

Mammography, however, is not practiced on a single dataset. Screening populations differ from one country, hospital, and scanner to the next \cite{mammoclean}, so a model built on one population will in practice be applied to patients it was not trained on. What matters for deployment is not which model performs best on its own data, but which model's knowledge \emph{transfers} to a new population. Most existing work evaluates these models within a single dataset \cite{mammobench, zafari2026cot}, which leaves this question unanswered: we do not know what governs how well a frozen model transfers across populations. In this paper, we address that question. We benchmark seven frozen foundation models across three screening populations, two from the United States (RSNA \cite{rsna} and EMBED \cite{embed}) and one from Vietnam (VinDr \cite{vindr}), using breast density as the task.

Our results do not fit the simple expectation. The specialist model transfers well to the Vietnamese population, where the general models collapse. Yet the same specialist fails on the second US population, even though its images look more similar to the specialist's training data than the Vietnamese images do. This pattern only makes sense once we stop asking whether a model is a specialist and instead measure how far the new population lies from the data the model has seen. We show that this distance predicts how much accuracy a model loses when it transfers. We then find that, for the specialist, image similarity fails to predict this distance: the population most similar in appearance to its source is the most distant in its features. This suggests that the specialist's apparent robustness reflects the population it was trained on, or that population's particular acquisition, rather than a general ability to generalize to new ones.

\section{Related Work}
\label{sec:related}
Foundation models are now widely used as frozen feature extractors for medical images. A pretrained backbone is kept fixed, a lightweight classifier is trained on its features, and that classifier is applied to a downstream task. General vision models like DINOv2 \cite{dinov2} and CLIP \cite{clip} give useful features with no medical training. BiomedCLIP \cite{biomedclip} and RadDINO \cite{raddino} adapt the idea to medical images, and Mammo-CLIP \cite{mammoclip} pretrains on mammograms directly. Training a linear classifier on frozen features is a common way to compare such representations \cite{kornblith2019}. Tested on one dataset, the more specialized model usually performs best.

The difficulty appears when the test data comes from a different source. Domain adaptation theory makes this precise: the error on a new domain is bounded by the training error plus a term that grows with the distance between the two distributions \cite{bendavid2010}. One way to estimate that distance is to train a classifier to tell the two sources apart, which is how dataset bias was first exposed \cite{torralba2011} and later used to align domains \cite{ganin2016}. Medical imaging shows this clearly. A model trained at one hospital can drop sharply at another, and a classifier can often identify the source hospital of an image with near-perfect accuracy \cite{zech2018}.

Mammography has its own sources of variation. MammoClean \cite{mammoclean} harmonizes several public datasets and shows that differences in acquisition and annotation can bias evaluation. Mammo-Bench \cite{mammobench} merges seven datasets into one to dilute any single source. Related work looks at fairness and clinical reasoning in mammography models \cite{zafari2026cot}. All of this treats dataset differences as noise to remove or average away. None of it asks what actually decides whether a frozen model carries over from one population to the next, or whether an apparent robustness advantage reflects genuine generalization or prior exposure to the target population. We investigate this directly.

\section{Datasets and Methods}
\label{sec:methods}

\begin{figure}[t]
  \centering
\includegraphics[width=\linewidth]{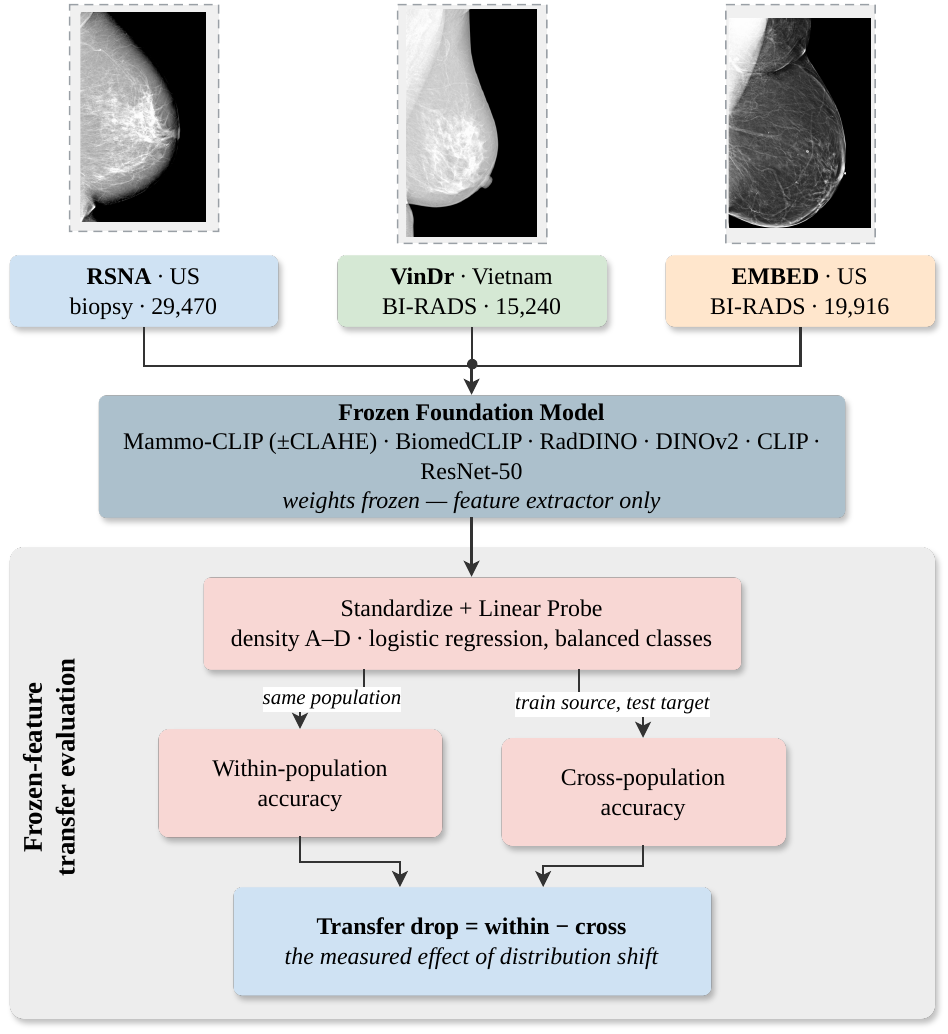}
  \caption{Cross-population transfer protocol. Each of seven frozen
  foundation models is used only as a feature extractor. A linear probe
  is trained on one screening population and applied both within that
  population and to a different one; the gap between the two, the transfer
  drop, isolates the effect of distribution shift across scanners,
  countries, and label protocols.}
  \label{fig:setup}
\end{figure}

\begin{figure}[t]
  \centering
  \includegraphics[width=\linewidth]{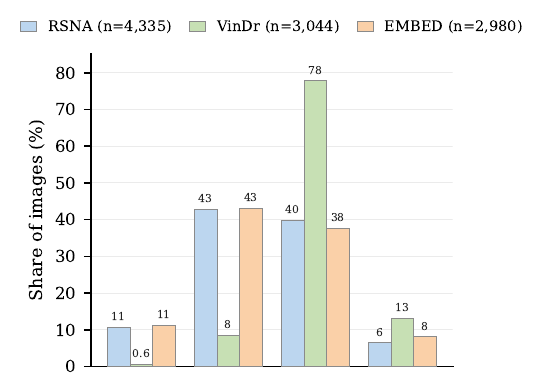}
  \caption{Breast density composition of the three populations, as the
  share of density-labelled images in each ACR category. The four bar
  groups, left to right, are categories A (almost entirely fatty) to D
  (extremely dense). The two US cohorts, RSNA and EMBED, have nearly
  identical profiles, while VinDr is markedly denser, concentrated in
  category C. Splits are stratified by density, so these shares reflect
  the full labelled subsets.}
  \label{fig:density}
\end{figure}

We evaluate transfer across three full-field digital mammography datasets drawn from different screening populations (Table~\ref{tab:datasets}). RSNA \cite{rsna} and EMBED \cite{embed} are US cohorts, while VinDr \cite{vindr} was collected in Vietnam, giving two same-country populations and one cross-country population. For all experiments we use breast density (a four-way ACR category, A--D) as the task. Density is assessed directly from the mammogram, and it is the one label annotated consistently across the three datasets. Malignancy labels are not comparable across these cohorts: RSNA provides biopsy-confirmed cancer, whereas VinDr and EMBED derive their labels from BI-RADS assessment rather than pathology. We therefore do not use cancer as a task. The three populations also differ in density composition (Fig.~\ref{fig:density}): the US cohorts concentrate in categories B and C, whereas VinDr is predominantly category C.

\begin{table}[t]
  \centering
  \caption{The three mammography populations. Image counts are the
  density-labelled subsets used for transfer, not the full cohorts.}
  \label{tab:datasets}
  \begin{tabular}{@{}lccc@{}}
    \toprule
    Dataset & Country & Density images \\
    \midrule
    RSNA  & US      & 29{,}470 \\
    VinDr & Vietnam & 15{,}240 \\
    EMBED & US      & 19{,}916 \\
    \bottomrule
  \end{tabular}
\end{table}

We benchmark seven pretrained models. Two are mammography specialists, Mammo-CLIP and a CLAHE-preprocessed variant of it \cite{mammoclip}. Two are general medical models, BiomedCLIP \cite{biomedclip} and RadDINO \cite{raddino}. Two are general-purpose
vision models, DINOv2 \cite{dinov2} and CLIP \cite{clip}. The seventh is an ImageNet-trained ResNet-50 baseline \cite{resnet}. Every model is kept frozen and used only as a feature extractor: each image is passed through the network once to obtain a feature vector, and no network weights are updated at any point.

On top of these frozen features we train a single linear probe. Features are standardized using statistics computed on the source training split, and a multinomial logistic-regression classifier is fit as in Equation~\ref{eq:probe}, where $\phi(\mathbf{x})$ is the frozen feature vector and $W, b$ are the only trained parameters. We sweep the regularization strength $C \in \{0.001, 0.01, 0.1, 1, 10\}$, select the value with the best macro-F1 on the validation split, and refit on the combined training and validation data. Balanced class weights are used throughout to account for density-class imbalance. The same probe is applied to every model, so any difference in performance reflects the frozen features rather than the classifier.

\begin{equation}
  \hat{y} = \mathrm{softmax}\!\big(W\,\phi(\mathbf{x}) + b\big)
  \label{eq:probe}
\end{equation}

To measure transfer, we train a probe on one population and apply it, unchanged, to the held-out test set of another. We report the \emph{transfer drop}, defined as the difference between the within-target accuracy and the source-to-target accuracy, both evaluated on the same target test set. A small drop means the features carry across the population change; a large drop means they do not. To test whether this drop is associated with how far apart two populations' features lie, we quantify distribution distance in two ways. First, we train a logistic-regression domain classifier on the frozen features to separate the two datasets, and report its ROC-AUC on a held-out split. An AUC near $1.0$ indicates easily separable, distant distributions; an AUC near $0.5$ indicates overlapping distributions. Second, because this measure saturates for far-apart pairs, we also compute the Euclidean distance between class-standardized feature centroids in a common feature space, which gives a graded measure comparable across dataset pairs. We relate these distances to the transfer drop using Spearman correlation.

\section{Results and Discussion}
\label{sec:results}
 
We first confirm that no model dominates within a single population. Trained and tested on the same dataset, the seven models sit within a comparable range of one another on each population, and the specialist is not the strongest reader. Mammo-CLIP places last on RSNA (60.6\% accuracy) and last on VinDr (67.6\%), and leads only on EMBED (68.0\%, behind its own CLAHE variant at 68.5\%). Within each population, in other words, specialization buys nothing on density, and the general models match or beat the specialist on its home-format task. The transfer behavior reported below is therefore not a byproduct of a within-population gap.
 
Transfer is where the models diverge. Holding the source population fixed at RSNA and moving the unchanged probe to each other population isolates the effect of the target population (Table~\ref{tab:transfer}). On the cross-country transfer RSNA$\rightarrow$VinDr, the specialist is by far the most robust model. Mammo-CLIP loses only 19.0~pp, while every general model collapses, shedding between 55.8~pp (ImageNet ResNet-50) and 64.7~pp (DINOv2). Read on its own, this suggests an advantage for mammography-specific features. However, VinDr was represented in Mammo-CLIP's pretraining data. Reported drops are point estimates over the held-out test split; bootstrap resampling gives 95\% intervals within roughly $\pm 2$ to $3$ percentage points, which does not alter the ordering.
 
The same-country transfer RSNA$\rightarrow$EMBED reverses the ordering completely. Here the general models barely move (RadDINO 1.1~pp, DINOv2 1.3~pp, BiomedCLIP 1.9~pp), while the specialist shows the largest drop of any model on any pair. Mammo-CLIP loses 42.4~pp, falling from 68.0\% within-population accuracy to 25.5\% under transfer. The model that was most robust to the distant Vietnamese population is the least robust to a second US population, even though EMBED is acquired on comparable equipment and looks more like RSNA than VinDr does. Robustness is thus not a fixed property of the specialist. It depends on the target, and moves in the direction opposite to image similarity.
 
\begin{table}[t]
  \centering
  \caption{Density transfer for the two fixed-source (RSNA) transfers.
  \emph{within} is within-target accuracy (\%); \emph{drop} is the transfer drop (pp), smaller being more robust. The most robust model reverses between  targets: the specialist owns the smallest drop on cross-country VinDr and the largest drop on same-country EMBED. Bold marks the smallest drop per target.}
  \label{tab:transfer}
  \setlength{\tabcolsep}{4pt}
  \small
  \begin{tabular}{@{}lcccc@{}}
    \toprule
     & \multicolumn{2}{c}{RSNA$\rightarrow$VinDr} & \multicolumn{2}{c}{RSNA$\rightarrow$EMBED} \\
    \cmidrule(lr){2-3}\cmidrule(lr){4-5}
    Model & within & drop & within & drop \\
    \midrule
    Mammo-CLIP           & 67.6 & \textbf{19.0} & 68.0 & 42.4 \\
    Mammo-CLIP (CLAHE)   & 67.8 & 19.5          & 68.5 & 29.8 \\
    \midrule
    BiomedCLIP           & 72.0 & 64.2 & 66.4 & 1.9 \\
    RadDINO              & 72.8 & 59.5 & 67.1 & \textbf{1.1} \\
    DINOv2               & 72.0 & 64.7 & 65.9 & 1.3 \\
    CLIP                 & 69.5 & 63.4 & 64.6 & 3.1 \\
    ImageNet ResNet-50   & 73.3 & 55.8 & 63.6 & 3.0 \\
    \bottomrule
  \end{tabular}
\end{table}
 
The reversal is puzzling only if robustness is treated as a fixed model property. It is instead strongly associated with how far the target population lies from the source in each model's own feature space. For every model and every ordered pair of populations we relate the transfer drop to the distribution distance between the two populations, measured by a domain classifier trained to separate their features (Section~\ref{sec:methods}). Across all $42$ model--pair combinations, the transfer drop rises with distance, with Spearman $\rho = 0.80$ ($p < 10^{-9}$, $n = 42$). Because the domain-classifier AUC and the transfer drop are both computed from the same frozen features, this association partly reflects shared geometry; the graded centroid distance, a coarser but structurally distinct measure, shows the same positive relationship ($\rho = 0.52$), suggesting that the observed pattern is not solely explained by the domain-classifier measure. In general, the further apart two populations sit for a given model, the more accuracy that model loses moving between them. This pattern is observed across specialist and general models, making model-specific distribution distance a strong empirical indicator of transfer loss.
 
Two aspects of the domain-classifier AUC matter here. The domain-classifier AUC saturates near $1.0$ for the far-apart pairs (RSNA--VinDr and VinDr--EMBED both average $\geq 0.999$ across models), so it cannot resolve differences among distant pairs. More telling, the RSNA--EMBED points do not form a single cluster: for the general models these two US populations are the least separable pair (mean domain-AUC $\approx 0.92$) and produce the smallest drops, whereas for the specialist the same pair is fully separable and produces the largest drops. The distance that governs transfer is therefore not fixed by the population pair; it depends on the model, which motivates a graded, model-specific distance measure and an analysis of what drives it.
  
To resolve the distant pairs we replace the saturating domain-classifier distance with the Euclidean distance between class-standardized feature centroids, which stays graded for far-apart populations. We then compare, for each model, the distance from RSNA to the cross-country population (VinDr) against the distance from RSNA to the second US population (EMBED). The ratio $d(\mathrm{RSNA},\mathrm{EMBED}) / d(\mathrm{RSNA},\mathrm{VinDr})$ summarizes which population a model treats as more foreign (Table~\ref{tab:reversal}).
 
For every general model the ratio is well below one (mean $0.26$): the two US populations sit close together and the Vietnamese population far away, as image similarity predicts. For the specialist the ordering inverts (mean ratio $2.29$), and the pattern is specific. Its RSNA--VinDr distance ($16.4$) is unremarkable, within the range spanned by the general models ($16$ to $24$); what stands out is its RSNA--EMBED distance ($42.2$ versus $4$ to $7$ for the general models). The specialist does not pull the seen VinDr closer so much as push the unseen EMBED far away. VinDr was the only one of the three populations in the specialist's pretraining data, while RSNA and EMBED were both unseen, so pretraining exposure alone cannot explain the effect: if it could, the unseen RSNA source would be an outlier too, and it is not.
 
We therefore report this reversal as a robust empirical observation rather than a settled mechanism. For the specialist, apparent image similarity does not align with transfer behavior: EMBED is the most RSNA-like population by appearance yet the most distant in its feature space, and the model that best tolerates the cross-country shift to VinDr is the most brittle on a second domestic population. Two explanations are consistent with the data but the present analysis cannot separate them: pretraining exposure, since VinDr was represented in Mammo-CLIP’s pretraining data, and dataset-specific sensitivity, since EMBED’s mixed vendors and synthesized 2D processing may affect a mammography-tuned encoder differently from the more general representations. Differences in density annotation, preprocessing, or other unmeasured dataset characteristics may also contribute. Distinguishing these explanations would require controlled pretraining ablations or an EMBED acquisition-stratified analysis, both beyond a frozen-feature study. Either way, the practical consequence is the same: strong within-population accuracy and mammography-specific pretraining did not confer robustness to an unseen population, even a superficially similar one.
 
\begin{table}[t]
  \centering
  \caption{Distance reversal. $d(\mathrm{R},\mathrm{V})$ and
  $d(\mathrm{R},\mathrm{E})$ are centroid feature distances from RSNA to VinDr
  and to EMBED; ratio $= d(\mathrm{R},\mathrm{E})/d(\mathrm{R},\mathrm{V})$. A
  ratio above one (bold) means the model treats the unseen EMBED as farther than
  the cross-country VinDr.}
  \label{tab:reversal}
  \setlength{\tabcolsep}{4pt}
  \small
  \begin{tabular}{@{}llccc@{}}
    \toprule
    Model & Pretrained on & $d$(R,V) & $d$(R,E) & ratio \\
    \midrule
    Mammo-CLIP          & VinDr       & 16.4 & 42.2 & \textbf{2.58} \\
    Mammo-CLIP (CLAHE)  & VinDr       & 19.7 & 39.5 & \textbf{2.01} \\
    \midrule
    BiomedCLIP          & none of the three & 18.0 & 5.2  & 0.29 \\
    RadDINO             & none of the three & 24.3 & 3.6  & 0.15 \\
    DINOv2              & none of the three & 16.6 & 5.1  & 0.31 \\
    CLIP                & none of the three & 15.7 & 4.1  & 0.26 \\
    ImageNet ResNet-50  & none of the three & 20.8 & 6.6  & 0.32 \\
    \bottomrule
  \end{tabular}
\end{table}
 
Two alternative explanations for the specialist's EMBED collapse can be ruled out. One is a simple intensity difference. EMBED images are darker on average than RSNA (mean breast-tissue intensity $0.38$ versus $0.46$). We corrected EMBED intensities to match RSNA and re-extracted all features; the RSNA$\rightarrow$EMBED drop was essentially unchanged (about $44$~pp), so the effect is not a brightness artifact.
 
A second possibility is that the specialist's EMBED features fail to encode density. They do not. Trained and tested within EMBED, the specialist reaches $68.0\%$ accuracy with $99\%$ of predictions falling within one ACR category, so its EMBED features carry density information cleanly. Under RSNA$\rightarrow$EMBED transfer the same features drop to $25.5\%$ with only $72\%$ of predictions adjacent and a growing one-class shift, the signature of decision boundaries that no longer align with the target feature space rather than of lost information. Running the identical experiment with DINOv2 gives the opposite outcome (within-EMBED $65.9\%$, RSNA$\rightarrow$EMBED $64.6\%$); for a model that never pretrained on either population, EMBED is close enough to RSNA that the boundaries transfer. 
 
\section{Conclusion}
We studied how frozen mammography foundation models transfer across
screening populations, benchmarking seven models on breast density across three cohorts from the United States and Vietnam. Within individual populations, the models perform comparably, and the mammography specialist holds no advantage. What decides transfer is not whether a model is a specialist but how far the target population lies from the source in its feature space, and across all model and population pairs the transfer drop rises with this distance (Spearman $\rho = 0.80$). For the specialist, that distance defies image similarity: it transfers best to VinDr, the one population in its pretraining set, yet is the most brittle model on a second US population it never saw, EMBED, even though EMBED is the most visually similar to its source. This may reflect prior exposure to the training population or a dataset-specific sensitivity to EMBED rather than a general robustness advantage across populations, and the two cannot be separated in a frozen-feature study. The practical implication is that strong within-population accuracy and mammography-specific pretraining do not guarantee reliable transfer to every new population, and models should be tested on unseen populations before deployment. Our results cover a single task, breast-density classification, chosen because its labels are consistent across the three populations. Future work should extend this analysis to more populations and tasks, and use controlled re-pretraining or an acquisition-stratified analysis to distinguish these explanations.

\section*{Acknowledgments}
This work was supported under the International Research Collaboration Co-Fund (IRCC) between Qatar University and University of Hyogo, grant number IRCC-2025-633.

\bibliographystyle{IEEEtran}
\bibliography{references}

@article{dinov2,
  title   = {{DINOv2}: Learning Robust Visual Features without Supervision},
  author  = {Oquab, Maxime and Darcet, Timoth\'ee and Moutakanni, Th\'eo and Vo, Huy V. and Szafraniec, Marc and Khalidov, Vasil and Fernandez, Pierre and Haziza, Daniel and Massa, Francisco and El-Nouby, Alaaeldin and Assran, Mahmoud and Ballas, Nicolas and Galuba, Wojciech and Howes, Russell and Huang, Po-Yao and Li, Shang-Wen and Misra, Ishan and Rabbat, Michael and Sharma, Vasu and Synnaeve, Gabriel and Xu, Hu and J\'egou, Herv\'e and Mairal, Julien and Labatut, Patrick and Joulin, Armand and Bojanowski, Piotr},
  journal = {Transactions on Machine Learning Research},
  year    = {2024},
  note    = {arXiv:2304.07193}
}

@inproceedings{clip,
  title     = {Learning Transferable Visual Models From Natural Language Supervision},
  author    = {Radford, Alec and Kim, Jong Wook and Hallacy, Chris and Ramesh, Aditya and Goh, Gabriel and Agarwal, Sandhini and Sastry, Girish and Askell, Amanda and Mishkin, Pamela and Clark, Jack and Krueger, Gretchen and Sutskever, Ilya},
  booktitle = {Proceedings of the 38th International Conference on Machine Learning (ICML)},
  pages     = {8748--8763},
  year      = {2021},
  volume    = {139},
  series    = {Proceedings of Machine Learning Research},
  publisher = {PMLR}
}

@article{biomedclip,
  title   = {A Multimodal Biomedical Foundation Model Trained from Fifteen Million Image--Text Pairs},
  author  = {Zhang, Sheng and Xu, Yanbo and Usuyama, Naoto and Xu, Hanwen and Bagga, Jaspreet and Tinn, Robert and Preston, Sam and Rao, Rajesh and Wei, Mu and Valluri, Naveen and Wong, Cliff and Tupini, Andrea and Wang, Yu and Mazzola, Matt and Shukla, Swadheen and Liden, Lars and Gao, Jianfeng and Crabtree, Angela and Piening, Brian and Bifulco, Carlo and Lungren, Matthew P. and Naumann, Tristan and Wang, Sheng and Poon, Hoifung},
  journal = {NEJM AI},
  volume  = {2},
  number  = {1},
  pages   = {AIoa2400640},
  year    = {2025},
  doi     = {10.1056/AIoa2400640}
}

@article{raddino,
  title   = {Exploring scalable medical image encoders beyond text supervision},
  author  = {P{\'e}rez-Garc{\'i}a, Fernando and Sharma, Harshita and Bond-Taylor, Sam and Bouzid, Kenza and Salvatelli, Valentina and Ilse, Maximilian and Bannur, Shruthi and Castro, Daniel C. and Schwaighofer, Anton and Lungren, Matthew P. and Wetscherek, Maria Teodora and Codella, Noel and Hyland, Stephanie L. and Alvarez-Valle, Javier and Oktay, Ozan},
  journal = {Nature Machine Intelligence},
  volume  = {7},
  number  = {1},
  pages   = {119--130},
  year    = {2025},
  doi     = {10.1038/s42256-024-00965-w}
}

@inproceedings{resnet,
  title     = {Deep Residual Learning for Image Recognition},
  author    = {He, Kaiming and Zhang, Xiangyu and Ren, Shaoqing and Sun, Jian},
  booktitle = {Proceedings of the IEEE Conference on Computer Vision and Pattern Recognition (CVPR)},
  pages     = {770--778},
  year      = {2016},
  doi       = {10.1109/CVPR.2016.90}
}

@inproceedings{mammoclip,
  title     = {{Mammo-CLIP}: A Vision Language Foundation Model to Enhance Data Efficiency and Robustness in Mammography},
  author    = {Ghosh, Shantanu and Poynton, Clare B. and Visweswaran, Shyam and Batmanghelich, Kayhan},
  booktitle = {Medical Image Computing and Computer Assisted Intervention -- MICCAI 2024},
  series    = {Lecture Notes in Computer Science},
  volume    = {15012},
  pages     = {632--642},
  publisher = {Springer Nature Switzerland},
  address   = {Cham},
  year      = {2024},
  doi       = {10.1007/978-3-031-72390-2_59},
  note      = {arXiv:2405.12255}
}

@inproceedings{mammobench,
  title     = {Mammo-Bench: A Large-Scale Benchmark Dataset of Mammography Images},
  author    = {Bhole, Gaurav and Suba, S. and Parekh, Nita},
  booktitle = {Computational Advances in Bio and Medical Sciences (ICCABS 2025)},
  series    = {Lecture Notes in Computer Science},
  volume    = {15599},
  pages     = {144--156},
  year      = {2026},
  publisher = {Springer},
  address   = {Cham},
  doi       = {10.1007/978-3-032-02489-3_11}
}

@article{vindr,
  title   = {{VinDr-Mammo}: A large-scale benchmark dataset for computer-aided diagnosis in full-field digital mammography},
  author  = {Nguyen, Hieu T. and Nguyen, Ha Q. and Pham, Hieu H. and Lam, Khanh and Le, Linh T. and Dao, Minh and Vu, Van},
  journal = {Scientific Data},
  volume  = {10},
  number  = {1},
  pages   = {277},
  year    = {2023},
  doi     = {10.1038/s41597-023-02100-7}
}

@inproceedings{zafari2025multi,
  title={Multi-Modal Deep Learning in Breast Cancer Diagnosis: A Review of Recent Advances},
  author={Zafari, Yalda and Elalfy, Roaa and Nouman, Muhammad and Al-Maadeed, Somaya and Khattab, Tamer and Rashed, Essam A and Mabrok, Mohamed},
  booktitle={2025 International Conference on Artificial Intelligence, Computer, Data Sciences and Applications (ACDSA)},
  pages={1--6},
  year={2025},
  organization={IEEE}
}

@misc{rsna,
  title        = {{RSNA} Screening Mammography Breast Cancer Detection},
  author       = {Carr, Chris and Kitamura, Felipe and Partridge, George and Kalpathy-Cramer, Jayashree and Mongan, John and Andriole, Katherine and Vazirabad, Maryam and Riopel, Michelle and Ball, Robyn and Dane, Sohier and Chen, Yan},
  howpublished = {Kaggle competition, \url{https://www.kaggle.com/competitions/rsna-breast-cancer-detection}},
  year         = {2022}
}

@article{embed,
  title   = {The {EMory} {BrEast} Imaging Dataset ({EMBED}): A Racially Diverse, Granular Dataset of 3.4 Million Screening and Diagnostic Mammographic Images},
  author  = {Jeong, Jiwoong J. and Vey, Brianna L. and Bhimireddy, Ananth and Kim, Thomas and Santos, Thiago and Correa, Ramon and Dutt, Raman and Mosunjac, Marina and Oprea-Ilies, Gabriela and Smith, Geoffrey and Woo, Minjae and McAdams, Christopher R. and Newell, Mary S. and Banerjee, Imon and Gichoya, Judy and Trivedi, Hari},
  journal = {Radiology: Artificial Intelligence},
  volume  = {5},
  number  = {1},
  pages   = {e220047},
  year    = {2023},
  doi     = {10.1148/ryai.220047}
}

@InProceedings{zafari2026cot,
  title     = {The Need to Move Beyond Explainability Toward Chain-of-Thought Reasoning: A Focus on {AI} for Mammography},
  author    = {Zafari, Yalda and Soliman, Shahd and Rahed, Essam A. and Mabrok, Mohamed},
  booktitle = {Proceedings of The Second AAAI Bridge Program on AI for Medicine and Healthcare},
  pages     = {322--329},
  year      = {2026},
  editor    = {Wu, Junde and Pan, Jiazhen and Zhu, Jiayuan and Luo, Luyang and Li, Yitong and Xu, Min and Jin, Yueming and Rueckert, Daniel},
  volume    = {317},
  series    = {Proceedings of Machine Learning Research},
  publisher = {PMLR}
}

@article{bendavid2010,
  title   = {A theory of learning from different domains},
  author  = {Ben-David, Shai and Blitzer, John and Crammer, Koby and Kulesza, Alex and Pereira, Fernando and Vaughan, Jennifer Wortman},
  journal = {Machine Learning},
  volume  = {79},
  number  = {1--2},
  pages   = {151--175},
  year    = {2010},
  doi     = {10.1007/s10994-009-5152-4}
}

@inproceedings{torralba2011,
  title     = {Unbiased Look at Dataset Bias},
  author    = {Torralba, Antonio and Efros, Alexei A.},
  booktitle = {IEEE Conference on Computer Vision and Pattern Recognition (CVPR)},
  pages     = {1521--1528},
  year      = {2011},
  doi       = {10.1109/CVPR.2011.5995347}
}

@article{ganin2016,
  title   = {Domain-Adversarial Training of Neural Networks},
  author  = {Ganin, Yaroslav and Ustinova, Evgeniya and Ajakan, Hana and Germain, Pascal and Larochelle, Hugo and Laviolette, Fran\c{c}ois and Marchand, Mario and Lempitsky, Victor},
  journal = {Journal of Machine Learning Research},
  volume  = {17},
  number  = {59},
  pages   = {1--35},
  year    = {2016}
}

@inproceedings{kornblith2019,
  title     = {Do Better ImageNet Models Transfer Better?},
  author    = {Kornblith, Simon and Shlens, Jonathon and Le, Quoc V.},
  booktitle = {IEEE/CVF Conference on Computer Vision and Pattern Recognition (CVPR)},
  pages     = {2661--2671},
  year      = {2019},
  doi       = {10.1109/CVPR.2019.00277}
}

@article{zech2018,
  title   = {Variable generalization performance of a deep learning model to detect pneumonia in chest radiographs: A cross-sectional study},
  author  = {Zech, John R. and Badgeley, Marcus A. and Liu, Manway and Costa, Anthony B. and Titano, Joseph J. and Oermann, Eric Karl},
  journal = {PLOS Medicine},
  volume  = {15},
  number  = {11},
  pages   = {e1002683},
  year    = {2018},
  doi     = {10.1371/journal.pmed.1002683}
}

@article{mammoclean,
  title={MammoClean: Toward Reproducible and Bias-Aware {AI} in Mammography through Dataset Harmonization},
  author={Zafari, Yalda and Pan, Hongyi and Durak, Gorkem and Bagci, Ulas and Rashed, Essam A. and Mabrok, Mohamed},
  journal={IEEE Access},
  year={2026},
  volume={14},
  pages={93834--93853},
  publisher={IEEE}
}

@article{zafari2025hybrid,
  title={A Hybrid CNN-VSSM model for Multi-View, Multi-Task Mammography Analysis: Robust Diagnosis with Attention-Based Fusion},
  author={Zafari, Yalda and Elalfy, Roaa and Mabrok, Mohamed and Al-Maadeed, Somaya and Khattab, Tamer and Rashed, Essam A},
  journal={arXiv preprint arXiv:2507.16955},
  year={2025}
}

\end{document}